\documentclass[conference,compsoc]{IEEEtran}

\usepackage{amsmath,amssymb,amsfonts,amsthm}
\usepackage{algorithmic}
\usepackage[ruled,linesnumbered]{algorithm2e}
\usepackage{graphicx}
\usepackage{textcomp}
\usepackage{xcolor}
\usepackage{subcaption}
\usepackage{hhline}
\usepackage{soul}
\usepackage{pgf}
\usepackage{enumitem}
\usepackage{microtype}
\usepackage{tabularx}
\usepackage{xspace}
\usepackage{comment}
\usepackage{tcolorbox}
\usepackage{hyperref}
\usepackage{adjustbox}
\usepackage{caption}
\usepackage{listings}
\usepackage{xcolor}
\usepackage{algorithmic}
\usepackage{stackengine}

\usepackage{makecell}
\usepackage{multirow}
\usepackage{booktabs}
\usepackage{array}
\usepackage{soul}
\usepackage{tablefootnote}
\usepackage{tikz}
\usetikzlibrary{shapes.misc}
\usepackage{balance}
\usepackage{tabularx}
\usepackage{amsthm}
\usepackage[numbers,sort&compress]{natbib}
\usepackage{svg}
\usepackage{threeparttable} 
\usepackage{ulem}
\theoremstyle{definition}

\definecolor{stepBlue}{RGB}{25,85,175}

\newcommand{\codestep}[1]{%
    \textcolor{stepBlue}{\bfseries #1}%
}

\definecolor{mGreen}{rgb}{0,0.6,0}
\definecolor{mGray}{rgb}{0.5,0.5,0.5}
\definecolor{mPurple}{rgb}{0.58,0,0.82}
\definecolor{mBlue}{rgb}{0,0,0.8}
\definecolor{backgroundColour}{rgb}{0.95,0.95,0.92}

\lstdefinestyle{RustStyle}{
    backgroundcolor=\color{backgroundColour},   
    commentstyle=\color{mGreen}\itshape,
    keywordstyle=\color{magenta}\bfseries,
    numberstyle=\tiny\color{mGray},
    stringstyle=\color{mPurple},
    identifierstyle=\color{black},
    basicstyle=\ttfamily\scriptsize,
    breakatwhitespace=false,         
    breaklines=true,                 
    captionpos=b,                    
    keepspaces=true,                 
    numbers=left,                    
    numbersep=5pt,                  
    showspaces=false,                
    showstringspaces=false,
    showtabs=false,                  
    xleftmargin=.02\textwidth,
    linewidth=\columnwidth,
    morekeywords={async,await,impl,trait,where,let,mut,const,ref,match,for,loop,if,else,while,break,continue,return,Self,super,self,enum,struct,fn,mod,use,extern,crate},
    escapeinside={(*@}{@*)},
    keywordstyle=[2]\color{mBlue}\bfseries, 
    aboveskip=0pt, belowskip=0pt
}

\DeclareRobustCommand{\halfcircle}{%
  \tikz[baseline=-0.5ex]{
    \draw (0,0) circle (1ex);
    \begin{scope}
      \clip (0,0) circle (1ex);
      \fill (-1ex,-1ex) rectangle (0,1ex);
    \end{scope}
  }%
}

\DeclareRobustCommand{\emptycircle}{%
  \tikz[baseline=-0.5ex]{
    \draw (0,0) circle (1ex);
  }%
}

\DeclareRobustCommand{\fullcircle}{%
  \tikz[baseline=-0.5ex]{
    \fill (0,0) circle (1ex);
    \draw (0,0) circle (1ex);
  }%
}

\newif\ifshowcomments
\showcommentstrue  

\newcommand{\rahul}[1]{%
    \ifshowcomments
        \textcolor{violet}{\textbf{R:} #1}%
    \fi
}

\newcommand{\trent}[1]{%
    \ifshowcomments
        \textcolor{red}{\textbf{TJ:} #1}%
    \fi
}

\IEEEoverridecommandlockouts

\title{SoK: How Smart Pointers Go Wrong – Risks to Spatial Memory Safety in Rust}

\author{
\IEEEauthorblockN{Rahul George, Javier Vargas\ddag\thanks{\ddag Author now works for Figure AI, but work was performed at UC Riverside.}, Manu Sridharan, and Trent Jaeger}
\IEEEauthorblockA{\textit{University of California, Riverside}}
}

\begin{document}
%

\maketitle

\begin{abstract}
Rust relies on smart and fat pointers that often combine pointers with metadata to provide safe memory access abstractions. Memory safety relies on preserving relationships among the pointer, referenced memory region, and any associated metadata (e.g., bounds). However, developers can implement their own smart pointer types, encoding type-specific relationships, and use existing smart pointers in unsafe ways. Despite Rust's safety guarantees, vulnerabilities have been caused by errors in maintaining the relationships necessary for spatial memory safety, which raises questions about how these vulnerabilities arise and the level of risk in current Rust programs. In this paper, we examine such questions by exploring the causes of reported vulnerabilities to identify the expected spatial invariants, characterize the operations that may invalidate those invariants, and identify the operations that may recover them.

We use this knowledge to evaluate existing Rust memory-safety defenses, including an empirical evaluation of a state-of-the-art static analysis tool. We also develop a static-analysis methodology to measure the prevalence of spatial invalidations and characterize where they occur in the smart pointer lifecycle.
Our study of the 95 most-downloaded Rust programs, including over 200 Rust libraries, identifies 18 user-defined smart pointer types with spatial metadata. We find that invalidations that may affect spatial memory safety occur across most smart pointer types (i.e., user-defined and standard), including during the creation of one smart pointer from another.
We further find that reasoning about spatial invariants is challenging as some user-defined types have invariants that span multiple metadata fields. Our evaluation of a recent static analysis approach also reveals limitations in detecting known vulnerabilities that arise from invariant violations. 
These findings demonstrate that the  safety of the smart pointer abstractions relies on spatial invariant management, which is not comprehensively addressed by existing defenses.



\end{abstract}

\section{Introduction}

  Rust is increasingly adopted as a memory-safe language for systems software, including the Servo web browser engine~\cite{servo}, operating system Redox OS~\cite{redox}, and the Linux kernel~\cite{rustForLinux}. Unlike raw pointers in C that can be used to access memory arbitrarily, often leading to memory errors that can be exploited in a variety of ways~\cite{cheng21tops}, Rust requires that pointers are only used in ways that result in well-defined behaviors (e.g., comply with memory safety).  However, Rust also allows uses that may cause undefined behaviors (e.g., use raw pointers in operations that may violate memory safety) within \textit{unsafe} code blocks.  To provide memory safe use of unsafe code, Rust allows programmers to define {\em smart pointers}, which encapsulate the use of raw pointer values behind safe interfaces, managing safe usage with metadata stored in the smart pointer. 
Alternatively, Rust generates fat pointers for dynamically sized types to provide memory-safe access for some system-defined uses.
We distinguish fat pointers from smart pointers because their metadata is largely managed by the compiler.  For simplicity, we use the term \emph{smart pointer} to refer collectively to smart and fat pointers in this paper unless their distinction is relevant.



While smart pointers are trusted by Rust to preserve memory safety, several memory error vulnerabilities have been caused by mistakes in managing a smart pointer's pointer value, its metadata, and associated referents~\cite{smallVecInsertManyCVE,rdiffCVE,smallVecSizeHintCVE,stackVecSizeHintCVE,nixAllocFFICVE,prettyTableCastBug,vmmemoryCVE2023,scratchpad2025TrackingBOF,arenavec2025AllocateInnerBOF,vecDeque2018CVE, toodee2025DrainColDropBOF,simpleSlabIndexCVE,simpleSlabRemoveCVE,wrongArgOrderVecCreationCVE,elfIncorrectSliceCreationCVE,calamineCVE, openSSLCVE}.  A common source of such errors is smart pointer types created by Rust developers, which we call \emph{user-defined smart pointers}. For example, a vulnerability in the user-defined smart pointer \textsc{SmallVec} incorrectly handled a user-provided size hint during reallocation, causing the required reallocation to be skipped and resulting in an out-of-bounds memory access~\cite{smallVecInsertManyCVE}.
Furthermore, ongoing efforts to expand the permissible operations on these smart pointers, such as type casts~\cite{deriveSmartPtrRFC,dstCoercionRFC}, can increase the range of operations that may cause vulnerabilities.

Several approaches have been proposed to improve memory safety in Rust, including fuzzing~\cite{androutsopoulos2025deepsurf,xu2024rpg,min2024erasan},
static analysis~\cite{chen2025typepulse,chen2026culpa,liu2025rusty},
formal verification~\cite{ayoun2025hybrid,gaher2024refinedrust},
and isolation~\cite{bang2023trust,almohri2018fidelius,liu2020xrust}.
However, type-specific smart pointer management complicates
reasoning about relationships among pointer values, metadata, and
memory regions, especially for user-defined smart pointers.
Bug detection approaches focus on specific memory errors or bug patterns, while formal verification requires manually written specifications and has limited support for some Rust features.
Some isolation-based defenses~\cite{kayondo2024metasafe} can protect metadata and validate specified invariants, but rely on developers to identify the relevant metadata and provide correct validation logic.
These limitations motivate a systematic study of smart pointer management.




Our key insight is that, despite Rust's safety guarantees, developers remain responsible for correctly managing smart pointers under increasingly complex programming paradigms.  
Spatial memory safety requires maintaining relationships between the pointer, the referenced memory region, and its spatial metadata. We  refer to these invariants as \emph{spatial invariants}.  User-defined smart pointers often encode metadata differently than for standard smart pointers, requiring type-specific spatial invariants whose violation can result in memory errors.  Spatial invariants can be disturbed by  operations that modify one or more of the relationships managed by the smart pointers, which we collectively call {\em spatial invalidations}. Programmers must ensure that a smart pointer's spatial invariants are preserved, including through recovery when invariants are violated, before subsequent uses that rely on them.



In this paper, we study the challenges in preventing vulnerabilities due to errors in managing smart pointer spatial invariants, with a focus on user-defined smart pointers.  We first study reported vulnerabilities  to characterize how spatial invariants can be invalidated in practice, identify the invalidating operations, and determine the challenges in invariant management that led to vulnerabilities. 
Based on this characterization, we derive a model of the smart pointer lifecycle that captures how spatial invariants are established, invalidated, and recovered, and the challenges programmers face in maintaining them.
We then use this model to evaluate existing defenses to determine their limitations in preventing vulnerabilities arising from spatial invalidations. 
Finally, we develop static analysis methodology to empirically measure the usage of smart pointers in real Rust applications, identify user-defined types and their prevalence, measure the frequency of spatial invalidations, and examine how spatial invariants are recovered.




Our study of the 95 most-downloaded executable Rust programs 
and over 200 Rust libraries used by these programs identifies several risks to spatial memory safety in Rust arising from its use of smart pointers, especially user-defined smart pointers.  
Overall, our analysis finds over 40,000 operations that may invalidate spatial invariants (i.e., spatial invalidations) in these programs across all smart pointers, including over 4,700 operations where invalidations occur when creating a new smart pointer from an existing one, called {\em propagations} in this paper, which are often associated with vulnerabilities.  
For user-defined smart pointers alone, we find that 44 of 95 programs employ at least one user-defined smart pointer type.  Our analysis identifies 949 operations that may invalidate spatial invariants for user-defined smart pointer types, including 338 that are associated with propagations.  We also find that the management of spatial metadata can vary significantly across user-defined smart pointer types, making it difficult to identify basic evidence of recovery.  Finally, we find that various defenses to prevent memory safety violations and/or their exploitation are insufficient to prevent smart pointer bugs from leading to exploitable vulnerabilities.  In particular, a recent Rust bug detection tool~\cite{chen2026culpa} fails to detect known vulnerabilities caused by spatial invalidations.
These findings demonstrate 
the importance of studying spatial invalidations and investigating how to address current limitations.


We make the following contributions in this paper:

\begin{itemize}
    \item
    \textbf{Characterization of Smart Pointer Vulnerabilities:}
    We conduct a study of reported spatial memory safety vulnerabilities
    and characterize how violations of spatial invariants can arise
    and lead to memory errors.

    \item
    \textbf{Model Spatial Safety Management for Smart Pointers:}
    We derive a model of spatial invariants for smart pointers and how these invariants should be recovered when invalidated.

    \item
    \textbf{Systematic Review of Rust Memory Safety Defenses:}
    We review research defenses for memory safety in Rust
    and use our lifecycle model to identify gaps in their
    ability to preserve spatial invariants.

    \item
    \textbf{Empirical Study of Spatial Invalidations:}
    We develop an analysis methodology to collect user-defined smart pointers, measure spatial invalidations and assess evidence of spatial invariant recovery. We also evaluate a recent static analysis approach on known vulnerabilities.

\end{itemize}





\section{Smart and Fat Pointers in Rust}
\label{sec:smart_pointers}


\subsection{Background}

Rust provides memory safety guarantees primarily through ownership and borrow checking. However, Rust permits programmers to perform operations that may cause undefined behavior per the Rust language semantics through the use of \textit{unsafe} blocks and functions~\cite{rustUnsafeSuperPowers},
such as dereferencing a raw pointer. Rust defines undefined behavior~\cite{rustUB} to include operations that may lead to memory errors, such as out-of-bounds memory accesses and use-after-free.  Safe Rust, in contrast, must never cause undefined behavior, a property Rust refers to as \textit{soundness}~\cite{rustSoundess, rustUB}. To satisfy soundness, the safe interfaces of libraries and types must not cause undefined behavior for any input permitted by the interfaces, including when these interfaces use unsafe code internally.   



One method that Rust developers employ to provide sound use of memory accesses that may be unsafe is to encapsulate such accesses within a smart pointer type.  
The Rust Book~\cite{rustSmartPointers} defines a
\textbf{smart pointer} as a data structure (i.e., data type) containing a
memory address (i.e., the \textit{pointer}) for performing memory accesses, often along with  bounds and other information (i.e., the \textit{metadata}) to enforce safety guarantees despite unsafe operations such as memory resizing (i.e., via reallocation) and pointer arithmetic.
Rust also employs \emph{fat pointers} to access dynamically
sized types (DSTs)~\cite{rustDST}. These pointers include metadata that can be used for memory safety and may be generated automatically by the compiler, or constructed explicitly by developers.
Note that fat pointers may be used to create new smart pointers and vice versa.



\begin{table}[t]
\centering
\footnotesize
\begin{tabularx}{\columnwidth}{l X X X}
\hline
\textbf{Type}  &\textbf{Class} &\textbf{Metadata} & \textbf{Purpose}    \\
\hline
Vec & Standard  &Len, Cap & Dynamic buffer  \\
\hline
SmallVec  & Non-Wrapper  & Len, Cap & Stack/heap dynamic buffer    \\
TinyVec  & Wrapper  & Len+Vec(Len,Cap) & Stack/heap dynamic buffer    \\
\hline

ndarray   & Non-wrapper   &  dim, strides, Len, Cap & N-dimensional array  \\  
BytesMut    & Non-wrapper   & Len, Cap, data & Mutable Reference-counted buffer\\
\hline
SparseSet   & Wrapper   &  len, 2*Vec(Len,Cap) & Sparse Set    

\\

\hline
\end{tabularx}
\caption{Examples of \textit{standard smart pointer types} and \textit{user-defined smart pointer types} in Rust.  Wrapper and non-wrapper classes specify whether a user-defined smart pointer type is built by encapsulating a standard smart pointer type.  The Metadata column refers to the fields that the types use to store  metadata.  Only spatial metadata is shown.}
\label{tab:smart_pointers}
\end{table}



Table~\ref{tab:smart_pointers} presents examples of six smart pointer types, including one standard smart pointer and five user-defined  types, along with their spatial metadata. 
The Rust standard library provides multiple smart pointer types (e.g., \textsc{Vec} and \textsc{VecDeque}), which we refer to as {\em standard smart pointers}.  Standard smart pointers provide safe memory access by maintaining the size of the allocated memory for the associated referent (i.e., \textsc{Cap} for capacity) and the size of the current amount of memory used from that allocation (i.e., \textsc{Len} for length).  Although these may be modified within unsafe code blocks and methods of the smart pointer type, safe interfaces use the associated metadata to enforce memory safety.
Note that the preservation of memory safety depends on correct implementation of the management of the pointer, memory region, and metadata as unsafe operations are performed.  

Developers can also implement their own smart pointer types, which we refer to as {\em user-defined smart pointers}.  These types may be used by multiple crates, including through transitive dependencies. Like a standard smart pointer type, user-defined smart pointer types include a pointer field and metadata for performing checks to enforce safety guarantees. 
We find that user-defined smart pointers are primarily used for  performance optimizations (e.g., stack-based buffers (\textsc{SmallVec})) and for additional functionality (reference-counted buffers (\textsc{BytesMut})).  To perform specialized operations safely, user-defined smart pointers may utilize additional metadata and/or operations beyond those provided with standard smart pointers.

User-defined smart pointer types may store metadata in their own fields or in fields of an encapsulated object.  Several user-defined smart pointer types store a standard smart pointer in a field as an encapsulated object, extending the standard smart pointer implementation directly by adding more metadata that is used for enforcement or to manage the  metadata (e.g., length) of the standard smart pointer.
Thus, we classify user-defined smart pointers into two classes:


\vspace{-2pt}
\begin{itemize}
    \item \emph{Wrapper}: A user-defined smart pointer type that contains a standard smart pointer and maintains additional metadata outside of the wrapped standard  smart pointer, which may be used in bounds checks or to modify the wrapped smart pointer's spatial metadata.
    \item \emph{Non-wrapper}:  A user-defined smart pointer type that does not contain a standard smart pointer.
\end{itemize} 
\vspace{-2pt}

\textsc{Sparseset} and \textsc{TinyVec} are wrappers, containing a standard smart pointer (see the use of \textsc{Vec} in \autoref{tab:smart_pointers}) and providing additional metadata. For example, \textsc{SparseSet} includes its own length metadata separate from its standard smart pointer, which it manages separately.  On the other hand, \textsc{Ndarray} and \textsc{BytesMut} are non-wrappers, storing metadata in their own fields, without using a standard smart pointer.

\subsection{Memory Safety of Smart Pointers}
\label{subsec:spatial_smart_ptr}










Smart pointers expose safe interfaces that are expected to preserve memory safety but may internally use unsafe code,
including memory accesses via raw pointers, introducing memory safety risks~\cite{min2024erasan}. For example, the safe method  \textsc{push} of the standard smart pointer \textsc{Vec} internally uses unsafe code to store values into the underlying memory region.
Preserving memory safety requires accurately maintaining the relationships involving the pointer, allocated memory region, and metadata, such as the length (i.e., the amount of the memory region used) and the capacity (i.e., the size of the memory region allocated) across these interfaces. User-defined smart pointers may impose additional relationships; for example, \textsc{ndarray} maintains dimensions and strides in addition to a length and capacity (see Table~\ref{tab:smart_pointers}), increasing the complexity of preserving memory safety.



Preserving spatial memory safety  requires that the metadata, pointer value, and the allocated memory region accurately represent the intended memory region~\cite{jones1997backwards}, in terms of {\em invariants}.  Operations that modify any of the metadata, the pointer value, or memory region may invalidate the invariants, so we refer to such operations as {\em invalidations}.  These operations include pointer arithmetic and reallocations. 
In this paper we focus on spatial invariants and operations that may invalidate the spatial invariants, i.e., spatial invalidations. 
Since invalidations may change the value of fields that encode the pointer and spatial metadata, subsequent operations may lead to out-of-bounds memory accesses if the affected fields are not updated as necessary to restore the invariants, even through safe Rust interfaces.  We demonstrate vulnerabilities that result from such flaws in \autoref{sec:vulnerabilities}.



Often the pointer value of a smart pointer (i.e., the \textit{raw pointer}) is extracted to perform operations using the raw pointer directly, which we call {\em escapes}.  Escapes allow the program to use the raw pointer to access memory, use the pointer as an argument in a foreign function interface (FFI), and create new smart pointers, possibly of a different type, which we call {\em propagation}.  Rust does not provide memory safety guarantees for escaped pointers.  If escapes are accompanied by invalidations, they can cause other types of vulnerabilities.  

Rust  neither specifies how spatial invariants should be maintained when invalidations occur nor enforces their preservation, although when such invariants are expected to hold in a program is actively being discussed by the Rust community~\cite{rustUnsafeFieldsRFC, rustInvariantDiscussion}. The Rust compiler enforces some language invariants~\cite{rustUnsafeFieldsRFC} assuming unsafe code upholds the necessary safety requirements. For example, the requirement that references~\cite{rustReferences} must not outlive the memory regions they reference is enforced largely through borrow checking. However, these language invariants do not capture all spatial invariants necessary for memory safety enforcement. Furthermore, Rust neither enforces any requirements on how smart pointers must be defined (e.g., a required trait or representation) nor is there a language-level mechanism\footnote{Rust is working on a language feature that could help aid identification~\cite{rustUnsafeFieldsGoal}} that can identify them.

The responsibility for preserving invariants in smart pointers also varies by interface.  Safe methods must preserve memory safety for all admissible inputs as part of the soundness requirement, whereas unsafe methods may require callers to preserve these relationships.  
For example, the \textsc{set\_len}  method in \textsc{Vec}  requires callers to ensure that the length is within the capacity. Violating these requirements can lead to vulnerabilities~\cite{calamineCVE,rdiffCVE}, as described in~\autoref{sec:vulnerabilities}.

\section{Threat Model and Scope}
\label{sec:threat_and_scope}




We study spatial memory
errors involving smart pointers that maintain spatial
metadata, such as length and capacity.
We  consider memory errors that arise through smart pointer operations or aliases derived from smart pointers. 
We consider Rust code, including Rust-side FFI interfaces, but exclude the foreign-language code.


We trust the Rust compiler and its enforcement of memory safety through ownership, borrow checking, and type checking. We  also trust the safe methods of standard smart pointers to preserve memory safety, given their extensive auditing and ongoing formal verification efforts~\cite{blanc2025lessons,cook2026verifying}.
We do not trust the user-defined smart pointer implementations, including their safe methods, or the unsafe methods of standard smart pointers to 
preserve the invariants necessary for memory safety.

We exclude temporal and initialization memory errors.
 We exclude memory errors that originate independently of the smart pointer or its aliases, including external corruption of smart pointer metadata.  
 We do not consider concurrency-specific bugs, such as data races, or violations that require reasoning about concurrent interleavings.

\section{Smart Pointer Vulnerabilities}
\label{sec:vulnerabilities}

\begin{figure}[t]
    \centering
    \includesvg[width=\linewidth, inkscape=force,
    inkscapelatex=false]{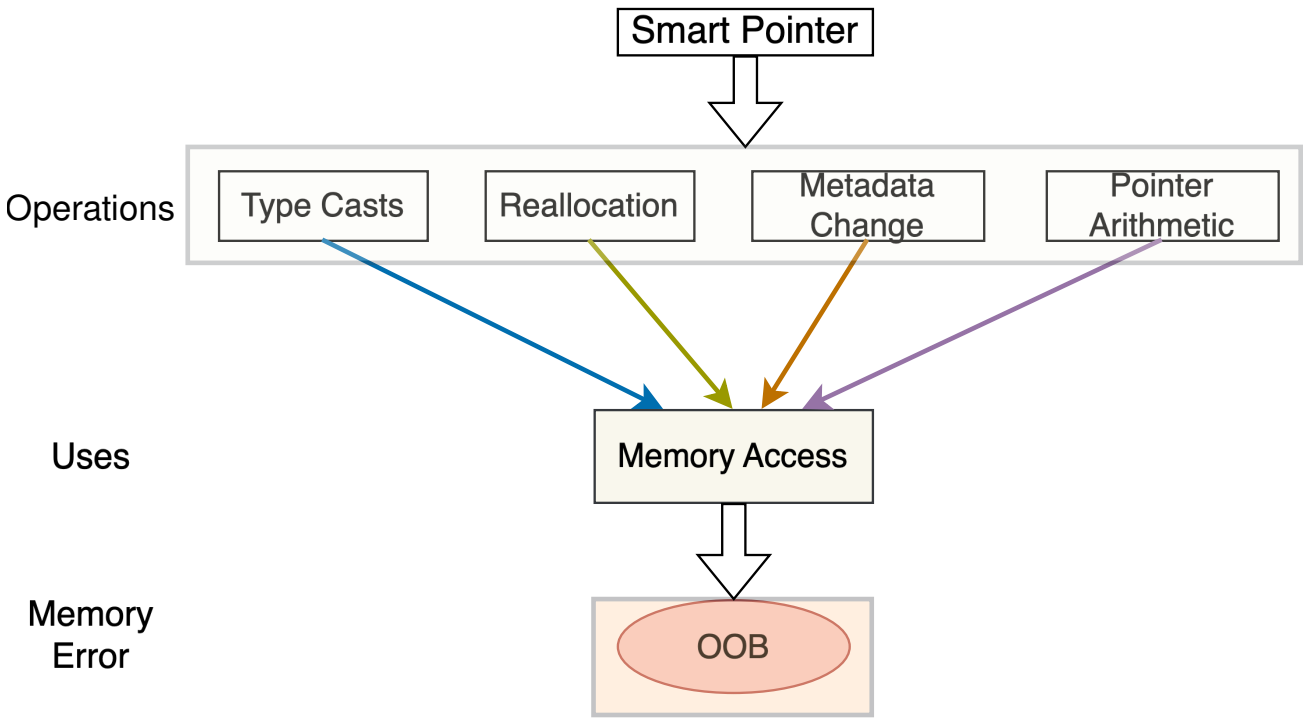}
    \caption{ 
    Operations on smart pointers that result in out-of-bounds  (OOB)
    memory errors. }
    \label{fig:vulnerabilities}
    \vspace{-0.1in}
\end{figure}

We used the RustSec~\cite{rustSecDB} database to collect spatial vulnerabilities involving smart pointers to assess their causes in this section.  We studied 17 spatial memory errors from RustSec to illustrate the different vulnerability mechanisms.  Appendix~\ref{app:vulnerabilities} lists these collected advisories and how they were collected.
Figure~\ref{fig:vulnerabilities} illustrates how failures in handling invalidations can lead to spatial memory errors upon subsequent use. The figure depicts only the relationships observed in the collected vulnerabilities. 

\subsection{Failures in Handling Reallocation}
\label{sub:vuln_realloc}

Reallocation of memory regions managed by smart pointers  supports dynamic growth. Incorrect handling of reallocation can result in the pointer referencing an unintended memory region or spatial metadata that does not reflect the intended memory region, which can lead to spatial errors.

\begin{lstlisting}[style=RustStyle, caption=Vulnerability due to an error in reallocation in  \textsc{SliceVec} smart pointer (RUSTSEC-2025-0053),label={lst:alloc_sec}]
fn main (){
    ...
    let mut slice_vec = arenavec::common::SliceVec::with_capacity(..);
    let elem = String::from("BUG");
    slice_vec.push(elem);
    ...
    let elem = String::from("BUG");
    (*@\codestep{//(1) Triggers reallocation (reserve)}@*)
    slice_vec.push(elem);
    let elem = String::from("BUG");
    (*@\codestep{//(3) Causes a Heap-Buffer-Overflow}@*)
    slice_vec.push(elem); 
}
pub fn reserve(&mut self, additional: usize) {
    let mut new_capacity = ..;
    // Compute new capacity 
    // Request additional memory 
    ...
    //(*@\codestep{(2) Capacity updated without sufficient memory}@*)
    self.capacity = new_capacity;
}
\end{lstlisting}

Listing~\ref{lst:alloc_sec} (RUSTSEC-2025-0053) demonstrates a vulnerability in the reallocation logic of the user-defined smart pointer \textsc{SliceVec} which uses arenas (i.e., pre-allocated memory regions) to manage memory. The \textsc{reserve} method requests additional memory from the arena. However, in some cases it updates the smart pointer's capacity without checking whether sufficient additional memory is available in the arena.

First, reallocation is triggered through subsequent stores to the memory region using the \textsc{push} method (step 1 at line 9). 
Second, the incorrect reallocation logic
updates the capacity without ensuring the necessary memory is available (step 2 at 20). Third,  a subsequent store leads to an out-of-bounds memory access (step 3 at line 12).

\subsection{Failures in Handling Pointer Arithmetic}
\label{sub:vuln_arithmetic}

Pointer arithmetic operations may update the value of a pointer field of a smart pointer or be used to create another smart pointer referencing a subregion of the object. 
Incorrect offsets, or incorrect spatial metadata even with an in-bounds pointer, can lead to out-of-bounds accesses.

\begin{lstlisting}[style=RustStyle, caption= Vulnerability due to an error in pointer arithmetic in \textsc{elf\_rs} (RUSTSEC-2022-0079),label={lst:creation_from_raw},]
pub struct Elf<'a, ET>(&'a [u8], PhantomData<ET>);
fn section_header_raw(&self) -> &[ET::SectionHeader] {   
(*@\codestep{//(1)Offset and length from  ELF header}@*)
let sh_off = self.elf_header().section_header_offset() as usize;
let sh_num = self.elf_header().section_header_entry_num() as usize;
unsafe {
(*@\codestep{//(2) Raw pointer created with offset applied }@*)
    let sh_ptr = self.content().as_ptr().add(sh_off);
(*@\codestep{//(3) Slice created from raw pointer and length}@*)
    std::slice::from_raw_parts(sh_ptr as *const ET::SectionHeader,
         sh_num )
  }
}
\end{lstlisting}

Listing~\ref{lst:creation_from_raw} demonstrates a
vulnerability in \textsc{elf\_rs}, a crate used to parse
ELF files. The method \textsc{section\_header\_raw} constructs a slice (fat pointer) of section headers by parsing the ELF header. However,  a malicious ELF header can provide an invalid offset or length, which can lead to spatial memory errors due to the lack of validation.


First, the offset \textsc{sh\_off} and  the length  \textsc{sh\_num}  are obtained from the ELF header without validation (step 1 at lines 4 and 5). The offset or length may describe a memory region beyond the intended region.
Second, applying an invalid offset can cause the resulting
raw pointer \textsc{sh\_ptr} to fall outside the original
memory region (step 2 at line 8).
Third, the function then constructs a new fat
pointer (i.e., a Rust slice) using
\textsc{slice::from\_raw\_parts} without validating
the pointer and length (step 3 at line 10). Subsequent accesses
through this slice, including in safe code, can lead
to out-of-bounds memory accesses.

\subsection{Failures in Handling Type Casting}
\label{sub:vuln_cast}




Programs may cast pointers to smart pointers or cast pointer
values within smart pointers. Casts between incompatible
memory layouts~\cite{chen2025typepulse} may directly lead to incorrect spatial metadata. Furthermore, casts of a smart pointer's pointer value that change the pointee size, particularly to a larger type, may cause spatial errors. This is because spatial metadata is often associated with the pointee type, and the new pointer may be used with unchanged spatial metadata. Rust's Clippy~\cite{rustClippy} linter includes checks for type casts involving fat pointers to highlight those risks. 




\begin{lstlisting}[style=RustStyle, caption= Vulnerability due to type casting (inconsistent layout) in \textsc{prettytable-rs} (RUSTSEC-2022-0074),label={lst:type_sec}]
 pub struct Table {
 format: Box<TableFormat>,
 titles: Box<Option<Row>>,
 rows: Vec<Row> }
 
 pub struct TableSlice<'a> {
 format: &'a TableFormat,
 titles: &'a Option<Row>,
 rows: &'a [Row] }

 impl<'a> AsRef<TableSlice<'a>> for Table
 fn as_ref(&self) -> &TableSlice<'a> {
 unsafe {
 (*@\codestep{// Type cast - incorrect metadata}@*)
  &*(self as *const Table as *const TableSlice<'a>)
  }
}
 // GDB Output : $8 as &Table, $7 as &TableSlice
 p &$8.rows // 0x7ff..82f0
 p $8.rows.len // 1
 p &$7.rows // 0x7ff..82e0
 p $7.rows.length // 93825009397280!
\end{lstlisting}

Listing~\ref{lst:type_sec} illustrates a problematic cast in \textsc{prettytable-rs}, where  the method \textsc{as\_ref}  casts a pointer to \textsc{Table} into a pointer to \textsc{TableSlice} (line 15). The two structures contain  a standard smart pointer (vector) and a fat pointer (slice) in their \texttt{rows} fields, respectively.

However, as both structures use the default representation (i.e., {\sc repr(Rust)~\cite{rustReprRust}}), the compiler is free to reorder the memory layout of either structure and does not guarantee compatible field layouts.
Consequently, the cast produces a reference whose fields do not correspond to the original object layout. In particular, the \textsc{rows} field of \textsc{TableSlice} (lines 21-22) (i.e., a fat pointer) does not point to the same memory location as the \textsc{rows} field of \textsc{Table} (lines
19-20) (i.e., a smart pointer), yielding corrupted fat pointer metadata - an incorrect length -  as confirmed by the GDB output.

\subsection{Failures in Handling Metadata Updates}
\label{subsec:incorrect_metadata}

Smart pointers update their metadata during their use and often provide interfaces for developers to change the metadata.
Incorrect spatial metadata can lead to spatial vulnerabilities when it enables accesses beyond the bounds of the intended memory region.

\begin{lstlisting}[style=RustStyle, caption=Vulnerability in \textsc{rdiff} due to incorrect metadata (CVE-2021-45694),label={lst:incorrect_md}]
pub fn new(mut reader:R, block_size: usize) -> Result<Window<R>> {
    let mut front = vec!(0;block_size);
    let size = try!(reader.read(front.as_mut_slice()));
    unsafe {
            (*@\codestep{// Incorrect Len}@*)
            front.set_len(size);
    }
 }
\end{lstlisting}

Listing~\ref{lst:incorrect_md} illustrates a vulnerability caused by an incorrect metadata update to a standard vector in the \textsc{rdiff} crate using the unsafe method \textsc{set\_len}. The length is changed (line 6) using a value returned by the user-provided input \textsc{reader:R} without validation (line 3).

The returned length can exceed the capacity, leading to subsequent out-of-bounds  memory accesses.  Rust does not ensure that the length metadata is in bounds when modified using the unsafe method \textsc{set\_len} unconditionally.  Checks are only added when
the program is built with undefined behavior checks~\cite{rustUBChecks}.

Such vulnerabilities can arise when smart pointer implementations rely on user-provided code (e.g., closures and trait implementations) that can modify the pointer, memory region, or metadata. 
For example, in the \textsc{vm-memory} crate (CVE-2023-41051) a user-provided trait implementation  performs pointer arithmetic given an offset, requested length and returns a new smart pointer (\textsc{VolatileSlice}).  The  calling code trusts that the returned smart pointer's length corresponds to the requested length, but Rust does not enforce that the user-provided code maintains this correspondence.

\section{Managing Spatial Invariants}
\label{sec:model}

\begin{figure*}[t]
    \centering
     \footnotesize
  \begin{minipage}[t]{0.48\textwidth}
       \vspace{0pt}
        \centering
    \includesvg[width=\linewidth]{figures/pointer_update_spatial.svg}
 \caption{{\bf Pointer Creation} creates smart/fat pointers from memory allocations.  {\bf Pointer Updates} apply spatial invalidation operations that may violate the spatial invariants, requiring  recovery to restore the invariants. The dashed outline indicates that recovery may not occur in practice.} 
    \label{fig:lifecycle}
\end{minipage}%
\hfill
  \begin{minipage}[t]{0.48\textwidth}
     \vspace{0pt}
        \centering
    \includesvg[width=\linewidth]{figures/pointer_propagation_spatial.svg}
     \caption{ {\bf Pointer Propagations} create a smart/fat pointer from an escaped   raw pointer from another smart/fat pointer, sometimes involving spatial invalidations that require recovery.}       
     \label{fig:pointer_propagation}
\end{minipage}
\vspace{-0.2in}
\end{figure*}




This section develops a model of how to manage spatial invariants for smart pointers.  This model defines representative spatial invariants and describes the  recovery required when they are violated by  spatial invalidation operations, either for an existing smart pointer or a new smart pointer derived from it.   

\subsection{Spatial Invariants}
\label{sub:invariants}

To preserve memory safety, a smart pointer must maintain its  {\em spatial invariants} at each use that relies on them.  
We show representative invariants relating the pointer value ($ptr$), the memory region ($R$) it references, and the spatial metadata (i.e., length and capacity) of a smart pointer.
For simplicity, we express capacity in bytes and length as the number of values stored. Each memory region to which a smart pointer refers has a $start$ and $end$ address, associated with the size $size = end-start$ used in its allocation.    

\begin{enumerate}
\item Pointer value  must be within the bounds of the intended memory region: 
$InBounds: ptr \in [start, end) $
\item The capacity to perform memory accesses must not exceed the distance from the current pointer value to the end of the memory region: $capacity \leq end - ptr$
\item The length of the sub-region of the memory region used to store data of $type$ must not exceed the capacity:  $ sizeof(type) * length \leq capacity$
\end{enumerate}



A challenge is that while these invariants capture common spatial safety requirements of smart pointers, user-defined smart pointers may encode these invariants in type-specific ways (choose arbitrary fields to store spatial metadata), and they may require additional type-specific invariants, as described in~\autoref{sec:smart_pointers}.

\subsection{Spatial Invalidations}
\label{sub:invalidations}



Figure~\ref{fig:lifecycle} shows how spatial invariants are established for a smart pointer and how they may be invalidated and recovered.  
First, when a {\em memory region} is allocated of a particular {\em size}, a {\em pointer} is generated to reference the memory region.  {\em Pointer creation} assigns  the spatial metadata and pointer values to fields in a smart pointer.




Prior research~\cite{condit2003ccured}  identified pointer operations (e.g., pointer arithmetic and type casts) as causes of spatial errors. We refer to these operations as raw pointer operations.   
However, not all such operations invalidate spatial invariants. For example,
pointer arithmetic that does not update a smart pointer's
pointer field does not invalidate its invariants, although
it may require a bounds check.  An invalidation must modify one of the pointer value, its metadata, or the memory region itself.



Spatial invalidations may change the pointer value (e.g., pointer arithmetic), memory region (e.g., reallocation), and/or spatial metadata (e.g., metadata changes) as shown in Figure~\ref{fig:lifecycle}.  
The vulnerabilities in
Figure~\ref{fig:vulnerabilities} illustrate incorrect
handling of these invalidation operations.
We consider the following  spatial invalidation operations:


\begin{itemize}
        \item  {\bf Pointer arithmetic}: an offset is used to change the smart pointer's pointer value

        \item {\bf Type cast}:
         the smart pointer's pointer  is cast to a type of a different pointee size or the smart pointer itself is cast to a type with a different memory layout 

        \item {\bf Reallocation}: a smart pointer is assigned to a new memory region  or the existing memory region is resized

    \item {\bf Metadata update}: where the value of a smart pointer's spatial metadata is changed. 


\end{itemize}


  Spatial invalidations that change the spatial metadata, pointer value, or memory region of an existing smart pointer are called {\em pointer updates}, as shown in Figure~\ref{fig:lifecycle}.  These invalidations may be followed by operations to recover the spatial invariants for the smart pointer, as described below.

 

Programs also extract the pointer value to operate on it as a raw pointer~\cite{rustPointer} in {\em escapes}. Raw pointers do not provide safety guarantees and are a known source of vulnerabilities~\cite{min2024erasan}. As shown in Figure~\ref{fig:pointer_propagation}, some raw pointers are used directly (e.g., passed to C/C++ via FFI or in unsafe Rust code), but some escaped pointers are also used to create new smart pointers, which we call {\em propagation}.  Vulnerabilities have been caused when spatial invalidations occur in the process of performing propagations, e.g., due to the transfer of invalidated state to the new pointer as shown in Section~\ref{sec:vulnerabilities}.

\subsection{Invariant Recovery}
\label{sub:recovery}

Figures~\ref{fig:lifecycle} and~\ref{fig:pointer_propagation}
show that when spatial invalidations violate invariants, they must be followed by operations that restore the invariants, which we call {\em recovery}, before any subsequent uses (e.g., memory accesses) that rely on the invariants.
The specific recovery operations depend on the change caused by the invalidation operation and the type-specific spatial invariants.  
 Below, we describe expected recoveries
assuming the representative invariants listed earlier. 
We consider each invalidation operation independently, assuming all applicable spatial invariants hold before the invalidation.
Subscripts $i$ and $i+1$ denote values
before invalidation and after recovery, respectively.
All applicable invariants must hold after recovery.


\begin{itemize}
        \item  {\bf Pointer arithmetic}: 

   For smart pointers that track capacity with respect to the pointer, such as \texttt{BytesMut}, the capacity metadata must be modified by the amount the pointer is changed: $capacity_{i+1} = capacity_{i} - (ptr_{i+1} - ptr_i)$
        
        The length metadata must be adjusted similarly as needed based on the offset applied.
  
        

        \item {\bf Type cast (pointer field)}: The length must be updated as necessary to ensure that the size of the memory region accessible through the new pointer type does  not exceed the available capacity : 
        $sizeof(newtype_{i+1}) \times length_{i+1} \leq capacity_i $.

    
        \item {\bf Type cast (smart pointer)}: When casting the smart pointer itself  the type cast must not affect the locations of the pointer or spatial metadata fields.

        \item {\bf Reallocation}: The  capacity must be updated for the reallocated memory region and the pointer must be updated if the memory region is moved:  $capacity_{i+1} \leq end_{i+1}-ptr_{i+1}$ and  $ptr_{i+1} \in [start_{i+1},end_{i+1})$.

    \item {\bf Metadata update}: Any metadata updates must be made to comply with spatial invariants.


\end{itemize}


Incorrect or missing recovery can cause vulnerabilities.
Maintaining spatial invariants is particularly challenging
for user-defined smart pointers as explained earlier.

\section{State of the Art Defenses}
\label{sec:defenses}


\begin{table}[t]
\centering

\footnotesize
\begin{tabularx}{\columnwidth}{@{}l X X X@{}}
\toprule
\textbf{Approach} & \textbf{Boundary Type} &
\textbf{Isolation Boundary} & \textbf{Mechanism} \\
\midrule
Fidelius Charm~\cite{almohri2018fidelius}
    & Code-based & Rust/External libraries & Kernel ext. \\
XRust~\cite{liu2020xrust}
    & Code-based & Safe/Unsafe Rust & SFI \\
PKRU-Safe~\cite{kirth2022pkru}
    & Code-based & Rust/External libraries & Intel MPK \\
TRust~\cite{bang2023trust}
    & Code-based & Safe Rust/Unsafe Rust and external libraries
    & SFI + Intel MPK \\
SandCrust~\cite{lamowski2017sandcrust}
    & Code-based & Rust/External library & Process isolation \\
SandCell~\cite{zhang2025sandcell}
    & Policy-based & Developer-defined components & Intel MPK \\
MetaSafe~\cite{kayondo2024metasafe}
    & Abstraction-based & Smart pointer fields/Other memory
    & Intel MPK \\
\bottomrule
\end{tabularx}

\caption{Isolation approaches with their boundary type, the boundary (trusted/untrusted), and underlying mechanism.}
\label{tab:isolation}
\end{table}

\begin{table*}[t]
\centering
\begin{tabularx}{\textwidth}{l c c c l}
\toprule
\textbf{Defense Class} &
\multicolumn{3}{c}{\textbf{spatial invalidation}} &
\textbf{Limitations} \\
\cmidrule(lr){2-4}
&
\textbf{Updates} &
\textbf{Propagation} &
\textbf{Escapes} &
\\
\midrule

Fuzzing
& \halfcircle
& \halfcircle
& \halfcircle
& automated harness generation is challenging; no coverage guarantees \\

Formal Verification
& \halfcircle
& \halfcircle
& \halfcircle
& Manually specified invariants; limited Rust feature support \\

Static Analysis
& \halfcircle
& \halfcircle
& \halfcircle
& Predefined bug patterns or specific safety properties;
may require manually specified invariants\\

Isolation
& \emptycircle
& \emptycircle
& \emptycircle
& Contains memory error ; does not validate invariants \\

MetaSafe
& \halfcircle
& \halfcircle
& \emptycircle
& Manual specification of complete validation logic, validates only at the end of the method \\
\bottomrule
\end{tabularx}

\caption{Coverage of spatial invalidation across the smart and fat pointer lifecycle by existing memory-safety defenses. 
\fullcircle indicates broad coverage of the corresponding spatial invalidation operation through detection, validation, or prevention; \halfcircle indicates partial or conditional coverage; and \emptycircle indicates no coverage.
}
\label{tab:rust_defenses_lifecycle}
\vspace{-0.1in}
\end{table*}



We review existing Rust memory safety defenses using our
lifecycle model, examining how they detect, validate, or
prevent spatial invalidations across pointer updates,
propagations, and escapes.
Table~\ref{tab:rust_defenses_lifecycle} summarizes this
coverage and remaining gaps.
We present key insights as \textbf{Takeaways (TA)}.
We find that no existing defense comprehensively addresses
spatial invalidations across the smart pointer lifecycle.


\subsection{Isolation}
\label{sub:isolate}

Rust programs can contain unsafe code and interact with external libraries in unsafe languages (C/C++) through FFI. 
Proposed isolation approaches aim to confine the impact of memory errors by restricting memory accesses across isolation domains.   However, restricting memory accesses alone does not prevent  spatial invariant violations or the resulting memory errors within an isolation domain.

\subsubsection{Isolating Unsafe Rust and External Libraries}

As shown in Table~\ref{tab:isolation}, existing isolation
approaches predominantly employ code-based boundaries that separate safe Rust from unsafe Rust and/or external libraries.
Earlier approaches~\cite{almohri2018fidelius, liu2020xrust, kirth2022pkru} provide limited coverage of memory objects accessed by unsafe code and often require manual annotations. TRust~\cite{bang2023trust}  automatically isolates memory objects accessed by unsafe Rust and external libraries. However, it groups all these untrusted objects, including those managed by smart pointers, into the same isolation domain limiting containment between these objects.


 SandCrust~\cite{lamowski2017sandcrust} provides process-level isolation of external libraries, incurring inter-process
communication overhead. SandCell~\cite{zhang2025sandcell}, supports finer-grained, developer-defined isolation boundaries  and supports
per execution instance isolation but requires manual policies.

\subsubsection{Isolating Smart Pointers}

 
 MetaSafe uses Intel MPK to isolate smart pointers (pointer and metadata fields) from unsafe code and external libraries, along with developer-specified dynamic validation of spatial invariants.
 However, developers must identify smart pointers, including user-defined types, and provide a custom validation method to enforce spatial invariants, whose correctness itself may be difficult to validate. Furthermore, this validation occurs only at the end of the method which may fail to prevent or detect memory errors that occur earlier as shown in~\autoref{sub:vuln_realloc}.
MetaSafe also does not consider spatial  invariant violations that may arise through smart pointer escapes to FFI.


 
 

\noindent
\tikz[baseline=(mycontent.base)]
    \node[
        fill=yellow!60, 
        draw=orange,    
        thick,
        align=justify,
        text width=0.95*\linewidth,
        rounded corners=2pt, 
        inner sep=5pt   
    ] (mycontent) {\textbf{TA 1:} 
Isolation alone restricts memory accesses but does not enforce smart pointer spatial invariants. 
MetaSafe supports invariant validation, but requires  developer-specified validation logic and does not  comprehensively enforce spatial invariants across invalidations and escapes.
};

\subsection{Fuzzing}
\label{subsec:fuzzing}


Fuzzing is widely used to detect memory safety errors in
Rust~\cite{cargofuzz,aflRust,rustFuzzingAuthority}.
Rust-specific approaches leverage structured input generation
and prioritize unsafe code and raw pointer operations
~\cite{rustArbitrary,androutsopoulos2025deepsurf,
zhuang2025don,paassen2025targeted,xu2024rpg,yu2026rustgo}.
However, fuzzing primarily detects memory errors rather than
smart pointer invariant violations, and automated harness
generation for user-defined smart pointers remains challenging.


\subsubsection{Sanitizers For Rust}
\label{subsec:sanitizers}

 Traditional sanitizers, such as  Address Sanitizer~\cite{serebryany2012addresssanitizer}, do not reason about smart pointer  spatial invariants nor leverage Rust's safety guarantees, thereby incurring significant overhead~\cite{min2024erasan}.  Table~\ref{tab:rust_sanitizers} summarizes  optimizations, and additional checks provided by Rust-specific sanitizers~\cite{min2024erasan, cho2024rustsan, xia2025litersan,braunsdorf2025safeffi}. 
However, these sanitizers primarily detect memory errors
rather than validate smart pointer spatial invariants.
LiteRSan~\cite{xia2025litersan}, for example, reuses spatial
metadata from standard smart pointers, assuming its correctness,
and may miss vulnerabilities caused by incorrect metadata
updates (Section~\ref{sec:vulnerabilities}).
Its checks for selected unsafe APIs do not generalize to
invariant validation, including metadata modifications
following FFI escapes~\cite{openSSLCVE}.

\begin{table}[t]
\centering
\begin{tabularx}{\columnwidth}{@{}X X X X@{}}
\toprule
\textbf{Sanitizer} &
\textbf{Check Optimization} &
\textbf{Metadata Optimization} &
\textbf{Additional Checks} \\
\midrule

ERASan~\cite{min2024erasan} &
Selective checks using raw pointers, aliases after drop or function return &
-- &
-- \\

RustSan~\cite{cho2024rustsan} &
Selective checks for memory accesses in unsafe code and objects modified in unsafe code &
Tri-state shadow metadata &
Cross-safety memory access checks \\

LiteRSan~\cite{xia2025litersan} &
Check elision using novel taint analysis &
Red-zone elimination and metadata reuse &
Pointer arithmetic, manually selected unsafe API and initialization checks \\

SafeFFI~\cite{braunsdorf2025safeffi} &
Check hoisting to pointer conversions &
-- &
Free-during-scope  and stack use-after-return checks \\

\bottomrule
\end{tabularx}
\caption{ Rust-specific sanitizers:
check optimization, metadata optimization, and additional
detection capabilities.}
\label{tab:rust_sanitizers}
\vspace{-0.1in}
\end{table}

\subsubsection{Harness Generation}
\label{subsec:harness_generation}

Fuzzing libraries containing user-defined smart pointers
requires harnesses that invoke their APIs.
Existing approaches generate harnesses using API dependency
graphs and usage patterns~\cite{jiang2021rulf,yin2024fries},
but remain limited in supporting complex and generic types
and in scalability~\cite{crabTree,carrott2025compositional}.
Recent LLM-aided approaches~\cite{androutsopoulos2025deepsurf}
improve support for complex types but remain limited in
resolving indirect calls, multi-threading, and generating
operation sequences involving \texttt{std::mem::forget}
~\cite{rustForget}.
These limitations restrict the ability to exercise sequences
of smart pointer operations that invalidate spatial invariants
and subsequently cause memory errors.



\noindent
\tikz[baseline=(mycontent.base)]
    \node[
        fill=yellow!60, 
        draw=orange,    
        thick,
        align=justify,
        text width=0.95*\linewidth,
        rounded corners=2pt, 
        inner sep=5pt   
    ] (mycontent) {\textbf{TA 2:} 
Existing sanitizers generally detect memory errors rather
than validate smart pointer spatial invariants. Limitations
in automated harness generation further restrict the
ability to exercise sequences of operations that cause
invariant violations to manifest as memory errors.
}; \\

\subsection{Formal Verification}
\label{subsec:formal_verification}


Formal verification can directly reason about smart pointer
spatial invariants, but depends on supplied specifications
and support for Rust semantics and language features.




\subsubsection{Model Checking}

Bounded model checkers, such as Kani~\cite{vanhattum2022verifyingKani}, require user-provided harnesses, assumptions, and manual invariants, specifically for user-defined smart pointers. Without these specifications, verification is limited to built-in checks that detect memory errors and undefined behavior. Bounded model checkers also suffer from scalability issues~\cite{scalabilityOfBMC}. Earlier work, CRUST~\cite{toman2015crust}, requires user-specified filters and lacks dynamic trait support limiting the code that can be verified.




\subsubsection{Deductive Verification}



Deductive verification approaches
~\cite{lehmann2023flux,denis2022creusot,ho2022aeneas,
astrauskas2022prusti,lattuada2023verus}
verify functional correctness and memory safety in Rust.
However, approaches such as Prusti~\cite{astrauskas2022prusti}
and Verus~\cite{lattuada2023verus} extend Rust's type
system through ghost types and type refinements but
have limited or no support for unsafe Rust.

Recent approaches, including Gillian-Rust
~\cite{ayoun2025hybrid} and RefinedRust
~\cite{gaher2024refinedrust}, support verification of
unsafe code but still require manually specified invariants.
Furthermore, incomplete support for raw pointer aliasing
limits reasoning about smart pointer propagations
~\cite{villani2025tree,jung2019stacked}.
Support for advanced Rust features, including traits,
closures, and dynamically sized types (DSTs), also
varies~\cite{gaher2026bringing}.

\noindent
\tikz[baseline=(mycontent.base)]
    \node[
        fill=yellow!60, 
        draw=orange,    
        thick,
        align=justify,
        text width=0.95*\linewidth,
        rounded corners=2pt, 
        inner sep=5pt   
    ] (mycontent) {\textbf{TA 3:} 
  Formal verification can validate smart pointer safety
invariants but requires manual specifications.
Incomplete support for advanced Rust features
(e.g., traits, closures, DSTs) further limits verification,
while the sufficiency of current alias models
for validating smart pointer invariants remains unclear.

    };

\subsection{ Static Analysis}


\begin{table}[t]
\centering
\footnotesize
\setlength{\tabcolsep}{3pt}
\begin{tabularx}{\columnwidth}{@{}X l c c c@{}}
\toprule
& & \multicolumn{3}{c}{\textbf{Detection Approach}} \\
\cmidrule(l){3-5}
\textbf{Tool} &
\textbf{Safety Property} &
\textbf{Pat.} &
\textbf{Mem.} &
\textbf{Inv.} \\
\midrule

Rudra~\cite{bae2021rudra}
& Spatial, Temporal, Initialization
& \checkmark & & \\

COIN~\cite{cheng2026illusion}
& Spatial, Initialization
&\checkmark & &  \\
Rupair~\cite{hua2021rupair}
& Spatial
& \checkmark &\checkmark & \\

Zhou~\cite{zhou2023securing}
& Spatial, Temporal
& & \checkmark & \\

SafeDrop~\cite{cui2023safedrop}, Yuga~\cite{nitin2024yuga}, Pincer~\cite{li2026raw}
& Temporal
& & \checkmark & \\


TypePulse~\cite{chen2025typepulse}
& Type
& & \checkmark & \\

MIRChecker~\cite{li2021mirchecker}
& Panic, Temporal
& & \checkmark & \\

MIRAI~\cite{mirai}
& User-specified
& & & \checkmark \\

CULPA~\cite{chen2026culpa}
& Spatial, Temporal, Init.
& & & \checkmark \\

UnsafeChecker~\cite{yin2026unsafechecker}
& Spatial, Temporal, Init.
& &\checkmark & \checkmark \\

FFIChecker$^{*}$~\cite{ffiChecker}, Rusty$^{*}$~\cite{liu2025rusty}
& Temporal
& & \checkmark & \\

\bottomrule
\end{tabularx}
\caption{ Rust static analyses with their
targeted safety properties and primary detection approach:
pattern-based (Pat.), memory safety errors (Mem.),
and invariant violation (Inv.). $^{*}$ indicates cross language approaches.}
\label{tab:static_analysis_tools}
\vspace{-0.1in}
\end{table}

Table~\ref{tab:static_analysis_tools} classifies Rust static
analyses by their targeted safety properties and detection
approaches: bug patterns, memory errors, and invariant
violations. We also distinguish Rust-only analyses from
cross-language analyses. However, existing approaches do
not comprehensively reason about smart pointer safety
invariants and how operations may invalidate these invariants.




\subsubsection{Rust Static Analysis}


Pattern-based analyses, such as Rudra~\cite{bae2021rudra}
and Clippy~\cite{rustClippy}, are limited to encoded bug
patterns and lints. Rupair~\cite{hua2021rupair} targets
vector-based buffer overflows, while COIN
~\cite{cheng2026illusion} uses LLMs to identify modular unsafe
functions and generate proof-of-concept exploits.



Other approaches detect specific memory safety errors
(\autoref{tab:static_analysis_tools}) rather than smart
pointer invariant violations. For example, an incorrect
length update may violate spatial 
invariants without immediately causing a memory error.



Invariant-based approaches reason more directly about
safety properties but remain limited by their specifications
and analysis scope. MIRAI~\cite{mirai} requires
user-specified invariants. UnsafeChecker
~\cite{yin2026unsafechecker} reasons about ownership,
object validity, and memory layout, but relies on modeled
API semantics and has limited support for invalidations
across method sequences.
Recent work, CULPA~\cite{chen2026culpa}, uses LLM-generated safety specifications for standard library APIs  to  identify invariant violations associated with spatial, temporal, and initialization  errors. We evaluate it's effectiveness in detecting known spatial vulnerabilities in ~\autoref{para:culpa}.




\subsubsection{Cross-language analysis}


Existing cross-language analyses~\cite{ffiChecker,liu2025rusty}
reason about temporal memory safety across FFI but do not
reason about smart pointer spatial invariant violations
arising from FFI escapes, which have led to
vulnerabilities~\cite{openSSLCVE}.


\noindent
\tikz[baseline=(mycontent.base)]
    \node[
        fill=yellow!60, 
        draw=orange,    
        thick,
        align=justify,
        text width=0.95*\linewidth,
        rounded corners=2pt, 
        inner sep=5pt   
    ] (mycontent) {\textbf{TA 4:} Existing static analyses do not comprehensively validate smart pointer spatial invariants, including across FFI. Even invariant-based approaches remain limited in modeling user-defined invariants, and in reasoning about invalidations and recovery.
   };

\section{Methodology}
\label{sec:methodology}


We develop analyses to (1) identify smart and fat pointer
creation, including propagation; (2) classify smart pointer
types as standard or user-defined; and (3) identify safety
invalidations and assess recovery for spatial invalidation.
We focus on stack-allocated smart pointers managing
heap-allocated memory, covering the vulnerabilities in
Section~\ref{sec:vulnerabilities}. Analyzing heap-allocated
smart pointers requires additional analyses and
annotations~\cite{kayondo2024metasafe}, which we leave
to future work.

\textbf{Setup}:  We employ static analyses over both Rust MIR and LLVM IR. We use Rustc $1.66$ with LLVM 13 for compatibility with the existing LLVM analyses on which our implementation relies. We use MIR analyses to analyze types, annotate allocation sites~\cite{cho2024rustsan}, FFI calls and  raw pointers~\cite{min2024erasan}. For the LLVM analyses, we employ a program-dependence graph~\cite{liu2017ptrsplit, huang2025beyond} (PDG) to model program control and data flows. The PDG captures data flow through def-use and read-after-write edges, with the latter computed using SVF's Andersen alias analysis~\cite{sui2016svf}, adapted for Rust~\cite{cho2024rustsan,min2024erasan}. The PDG resolves indirect calls by matching   function type signatures.


\textbf{Dataset}: We analyze the 95 most-downloaded  executable programs from the official community registry~\cite{cratesIO} as of May 31, 2026 that compile successfully with our Rust compiler, which use 216 libraries. Some Rust programs fail to compile due to compiler version compatibility issues~\cite{libRS}.   We do not analyze libraries independently, as standalone library compilation generates incomplete LLVM IR because generic code is only monomorphized at call sites~\cite{monomorphizationRust}.


%



\textbf{Data Flow Analysis}:
We develop path-insensitive, field-sensitive, context-sensitive, inter-procedural forward and backward value flow traversals that identify sinks and sources respectively for a given value. The traversals iteratively follow each newly found value until reaching a fixed point or a limit of 500 unique call string contexts with a call string depth of 1~\cite{SharirPnueli1981}.
Thus, these bounded analyses trade soundness for scalability and may cause the analyses to miss relevant data-flows. 

\textbf{Analysis Limitations}:
Bounded data flow analysis may underestimate smart pointer creation, propagation, and invalidation operations, when these operations occur beyond the analysis bound.  We also exclude smart pointers for which type information is unavailable, which may cause us to underestimate the prevalence of user-defined smart pointer types.


\textbf{Dataset Limitations}: 
Our use of rustc 1.66 
may bias the dataset as more recent Rust programs may not compile using that version.  
The potential bias could be mitigated by manually finding versions of more recent programs that cannot be compiled by rust 1.66.

\subsection{Identifying Smart Pointer Creation}
\label{subsec:creation}


The identification of smart pointers involves mapping allocation sites to structures on the stack that store both the pointer assigned to the allocation and the size of the allocation.  
Note that we count the number of such smart pointer structures with the pointer and size in their fields as  {\em smart pointer instances}. Fundamentally, this analysis is  a combination of forward and backward data-flow taint analysis to identify relationships among allocation sites, smart pointer instances, and stores to their fields. However, there are a few nuances.





First, we may have to track the data flow through multiple stores to find an instance that stores both the pointer and the size.  We first identify candidate smart pointers by tracking the forward data flow of the pointer value produced by an allocation site to a store.  For each candidate, we use backward data-flow analysis from these stores to identify the smart pointer instance and its data type.
We then  have to determine whether a size value is stored in another field in the same instance.

Second, there may not be a data flow from the size used at the allocation site to the sink.  Instead, the allocation size value could originate from an earlier source.  Thus, we perform a backward data-flow analysis from the size value used in an allocation site to identify its sources.  Then, we perform a forward data-flow analysis to find stores to instances.

Third, to identify creation through propagation, we track the data flow of pointer field values from the identified smart pointer instances to other structures, then check whether the corresponding size values flow to the same instance.

\subsection{Classifying Identified Smart Pointers}
\label{subsec:classify}


We classify the identified smart pointer types, with pointer and size data flow into their instances, into standard or user-defined using LLVM IR type information.  Standard smart pointers and fat pointers use well-known data types and can be identified easily. 
When LLVM IR type information is unavailable or incomplete, we use MIR type information.
We exclude instances whose type cannot be identified, or that lack fields (directly or nested) that can store pointer and spatial metadata.



There are two cases to consider as user-defined smart pointer types may wrap some standard smart pointers (i.e., contain a standard smart pointer), as described in~\autoref{sec:smart_pointers}.   
First, if the identified non-standard smart pointer type  does not contain a standard smart pointer type, this type is classified as a candidate non-wrapper user-defined type.  Second, if the  identified  non-standard smart type contains a standard smart pointer  then we further require that the containing type includes at least one scalar field outside of the contained standard smart pointer  to classify the type as a candidate wrapper user-defined smart pointer. These fields could either directly be used to enforce memory safety (e.g., a bounds check) or impact the spatial metadata in the standard smart pointer (e.g., to modify the length).  
This simple heuristic prunes a significant number of cases, and saves us from having to provide type-specific analyses.  All remaining cases are classified as standard smart pointers.

However, Rust does not explicitly identify user-defined smart pointers or fields that participate in spatial safety invariants. The presence of pointer and size fields alone is insufficient to prove the classification, as it depends what fields are really used in spatial invariants (e.g., bounds checks, to modify length) and that is type-specific. For example, a type may use a field to store the allocation size but delegate maintaining spatial memory safety to a contained standard smart pointer.  Furthermore, bounds checks may be implemented in different ways or transformed by compiler optimizations and type information for nested types may be incomplete.
Thus, we manually inspect the  candidate non wrapper user-defined types to find evidence that  any of its fields are used in a bounds check.  For wrapper types, we also check if at least one field outside of the contained standard type is used in a bounds check, or is used to modify the spatial metadata (length or capacity) of the contained type.

\subsection{Identifying Spatial Invalidations}
\label{sub:updates}



To identify spatial invalidations, we use the forward data flow analysis from each smart pointer's pointer  field to identify raw pointer operations.  Since these operations do not necessarily cause spatial invalidations, we examine their sinks to determine whether they update same smart pointer or propagate to another smart or fat pointer.
We  conservatively identify reallocation spatial invalidation operations separately by checking whether a smart pointer instance's pointer field receives data flow from more than one allocation site. We identify metadata updates by tracking forward data flow from
each smart pointer's size field, using the known length field
for standard smart pointers.

We conservatively identify pointer escapes to FFI because determining whether spatial invalidation occurs for these cases requires analyzing data flow across the FFI boundary. For user-defined smart pointers, we additionally record whether pointer arithmetic or a type cast occurs before the FFI call.




We use accesses to a smart pointer's size field as coarse evidence of recovery which may produce false positives and false negatives.
For each invalidated smart pointer, we first check intra-procedurally whether a recovery operation dominates a subsequent memory access through the smart pointer.
For inter-procedural cases, we perform a  bounded breadth-first search (for scalability) over SVF's call graph to identify a path from the invalidation operation to a subsequent memory access that does not pass through a function containing a recovery operation (i.e., a size field access). In case the search reaches the depth limit (10), we conservatively mark the  invalidation  as lacking recovery. 
Identifying recovery does not guarantee that it is performed correctly, only that evidence of recovery exists.

\section{Evaluation}
\label{sec:eval}

\begin{table*}
\footnotesize
\centering
\begin{tabularx}{\textwidth}{|@{}l X |r r r r| r r | r r |}
\hline
& &  \multicolumn{4}{|c|}{\textbf{Prevalence}} & \multicolumn{2}{c|}{\textbf{\# Operations}} & \multicolumn{2}{c|}{\textbf{\# Invalidations}} \\
\hline
\textbf{Type} & \textbf{Purpose} & \textbf{Prog.}  & \textbf{Instances} & \textbf{Rev. Deps} & \textbf{Down.}   & \textbf{Raw Ops} & \textbf{Props} & \textbf{Updates}  & \textbf{Props w/ SI}\\
\hline
\path{Bytes}~\textsuperscript{M} &  Immutable buffer  & 2  & 416 &17,857 & 1.2B & 0  & 0  & 4 & 0   \\
\path{BytesMut}~\textsuperscript{M} & Shared buffer  & 2 & 236 &17,857 & 1.2B   & 2,412   & 329 & 243  & 250  \\
\path{RawTableInner} & Hash Map  & 40 & 6,314 &2,497  &2.9B  & 42  & 3 & 143    & 0 \\
\path{RawIterRange}~\textsuperscript{M} & Hash Map Iterator & 2 &  621  &2,497  &2.9B & 0  & 0 & 96   & 0  \\
\path{Buf32}~\textsuperscript{M} & Buffer & 1 &28  &102  &123M & 0  & 0 & 2    & 0  \\
\path{Tendril}~\textsuperscript{M} & Shared String 
&  1 &32  &102  &123M  & 43  & 26   & 2    & 3 \\
\path{TinyVec}~\textsuperscript{W} & Stack/Heap Buffer & 4 & 73 &271 &847M & 83   & 20 & 13   & 0 \\
\path{SmallVec}~\textsuperscript{M} & Stack/Heap Buffer  & 1 &9  &4,405  &1.38B & 694 & 130  & 6    & 78 \\
\path{Buffer}~\textsuperscript{M} & Double-Ended Queue 
 &  1 &9  &144 &729M & 8  & 0 & 3    & 0  \\
\path{IntoIter} & 
Hash Map iterator   & 2 &5 &299 &332M & 0 & 0  & 5   & 0  \\
\path{Attributes}~\textsuperscript{W}  & Stack/Heap Buffer 
 & 3 &11 &208 &619M  & 12  & 0 & 3   & 0   \\
\path{SubRange} &  Byte range & 1 &1 &208 &619M  & 0  & 0  & 0  & 0  \\
\path{SparseSet}~\textsuperscript{WM}  & Sparse Set  & 4 &32 &220 &1.43B & 210  & 91 & 35    & 2  \\
\path{BitMapBackEnd}~\textsuperscript{WM}  & Bitmap 
 & 1 &2  &15 &11M  & 12  & 0  & 17  & 0 \\
\path{HeaderMap}~\textsuperscript{WM}  & HTTP header map  & 2 &91 &8,661 &1.2B  & 65  & 12 & 26    & 0  \\
\path{IfdEntry}~\textsuperscript{WM}  & Image buffer & 1 &6 &6 &11M & 160  & 51 & 4   & 4  \\
\path{SliceDeque}~\textsuperscript{M} & Ring buffer & 1 &9  &13 &2M & 18   & 2 & 7  & 1  \\
\path{Encoder}~\textsuperscript{WM}  & Compression Buffer   & 1 &7 &220 &83M & 11 & 0  & 2    & 0  \\
\hline 
Total & All User-Defined  & 44 & 7,902 & - & - & 3,770 & 664 & 611  & 338 \\
\hline
Standard & Vec, VecDeque   & 95  &36,903 & - & - &186,181    & 29,937 &36,114   & 4,366   \\
\hline
\end{tabularx}
\caption{User-defined smart pointer types with their classification, their prevalence across programs, operation counts (raw pointer operations (Raw Ops) and propagations (Props)), and spatial invalidation counts (pointer updates (Updates) and propagations with spatial invalidation (Props w/SI)).  The final row reports aggregate counts for standard smart pointers.$^{W}$ represents wrapper user-defined types and $^{M}$ represents types that exhibit metadata updates. Prog., Rev. Deps and Down. represent the number of programs, reverse dependencies, and downloads, respectively.  
} 
\label{tab:confirmed_types}
\end{table*}

In this section, we  aim to answer the following questions:

\begin{itemize}

\item \textbf{RQ1: Prevalence of User-Defined Spatial Smart Pointers } 
 What  user-defined spatial smart pointers are used in Rust programs? How prevalent are they in our program corpus and in the broader Rust ecosystem?  

 \item \textbf{RQ2: User-Defined Type Properties} 
  How are these user-defined smart pointers implemented? Do they often contain unsafe code or accept user-provided code? 
  

\item \textbf{RQ3: Spatial Invalidation and Propagation }
 How common are spatial invalidations of a smart pointer (i.e., pointer updates) in Rust programs? 
  How often do raw pointers from smart pointers propagate into another smart pointer, or escape to FFI? How often are these propagations accompanied by spatial invalidation?  
 
 

\item \textbf{RQ4: Spatial Invariant Recovery and Preservation}
Do user-defined smart pointers employ complex recovery mechanisms not captured by our recovery heuristic (size field accesses)? 
How effective is an existing static analysis (CULPA~\cite{chen2026culpa}) tool
in detecting spatial vulnerabilities that arise from failures to preserve spatial invariants ?




\end{itemize}


Our study of the 95 most-downloaded executable programs identifies 18 user-defined types which appear in 46\% of the programs and are widely used across the Rust ecosystem. Fourteen of these types contain unsafe code which must preserve their spatial invariants. We further find that spatial invalidations through pointer updates occur across nearly all user-defined smart pointer types, while spatial-invalidating propagations occur across six distinct types compared to two standard smart pointer types.

These results highlight the challenges of spatial invariant management in Rust smart pointer abstractions.
First, we find that spatial invalidations are prevalent across both standard and user-defined smart pointers, and that user-defined smart pointers exhibit invalidations across a diverse set of types. Second, our analysis of identifiable recovery illustrates the complexity of reasoning about spatial invariants, as they may span multiple metadata fields and representations. Finally, our evaluation of a state-of-the-art Rust safety analysis, CULPA (see~\autoref{para:culpa}), highlights limitations in detecting vulnerabilities that arise from failures to preserve spatial invariants.

\begin{table}[t]
\footnotesize
\centering
\begin{tabularx}{\columnwidth}{l c c}

\toprule
\textbf{Pointer Class} & \textbf{Instances}   & \textbf{Percentage of Programs} \\
\midrule
 Standard  & 36,903 & 100\% \\ 
Fat Pointers  & 41,087 & 100\% \\ 

User-Defined  &  7,902  & 46\%\\ 
\quad Wrapper User-Defined  & 222  & 16\%\\ 
\quad Non Wrapper User-Defined  &7,680     & 44\%\\ 
\midrule
Total   & 85,892  & -\\
\bottomrule
\end{tabularx}
\caption{Aggregate distribution of smart and fat pointer  instances  }
\label{tab:smart_ptr_aggregate}
\end{table}

\subsection{Prevalence of User-Defined Smart Pointers}


\textbf{Types}  Our analysis identified 319 candidate user-defined smart pointer types based on pointer and spatial metadata data flow, and our subsequent classification (i.e., presence of scalar fields in containing types) reduced these to 78 candidates. We manually verified these (approximately 1-2 human-hours) by checking whether they contain spatial metadata, as described in Section~\ref{subsec:classify}. We confirm 18 user-defined smart pointer types upon manual verification. The remaining 60 types contain, or wrap, a standard smart pointer together with other application specific data  unrelated to spatial memory safety. 
As discussed in~\autoref{subsec:classify}, our automated analysis cannot distinguish whether these types maintain additional fields that encode spatial metadata or modify the metadata of the contained smart pointer.

\autoref{tab:confirmed_types} presents the \textbf{18} confirmed  user-defined smart pointer types, the number of instances found for each type and the number of programs in which they were identified. Of these 18 types, we find 7 are wrapper user-defined smart pointer types. 
We note that two of the user-defined types have had memory safety vulnerabilities (\texttt{BytesMut}, \texttt{SmallVec}) in prior versions.

\textbf{Prevalence} 
Table~\ref{tab:smart_ptr_aggregate} presents the distribution of   smart pointer instances, including fat pointer instances.  We observe that standard smart pointers (43\%) and fat pointers (48\%) account for the majority of the pointer instances, while the confirmed user-defined pointer instances account for the remaining $9\%$. Of these $7,902$ user-defined smart pointer instances, wrapper user-defined 
instances account for $222$ and non-wrapper types account for $7,680$ instances. 


We find that the \textsc{RawTableInner} is the most commonly used smart pointer type. It is part of a widely adopted hash table implementation that is also used in the Rust standard library. While these user-defined smart pointers account for only 9\% of all identified pointer instances they are present in 44 of the 95 programs (46\%). Across the 95 programs, wrappers appear in 16\% and non-wrappers in 44\%. Excluding the two user-defined types for hash table implementation (\textsc{RawTableInner} and \textsc{RawIterRange}), we find that user-defined types are present in 15 of the 95 programs (16\%). Thus, they are relatively sparse among all identified pointer instances but occur in a substantial fraction of real Rust programs, with prevalence largely driven by  a single widely adopted hash table implementation.

\textbf{Prevalence in the Rust Ecosystem.}
To assess the broader prevalence of these user-defined smart pointers beyond our corpus, we examine the download counts and reverse dependencies of the libraries that implement these types. We find that these libraries have between 2 million and 3 billion downloads, with reverse dependency counts ranging from 6 to 17,000. For example, \textsc{Bytes} and \textsc{BytesMut} are
implemented in the \textit{bytes} library, which has over
17,000 reverse dependencies. This indicates that several of these smart pointer types are implemented in widely adopted Rust libraries, extending their relevance beyond the studied corpus.

\begin{table}[h]
\footnotesize
\centering
\begin{tabular}{lcc}
\toprule
\textbf{Characteristic} & \textbf{\# Types} & \textbf{\# Methods} \\
\midrule
Contains unsafe code  & 14 & 211  \\
\quad Safe methods   & 12 & 137 \\
\quad Unsafe methods  & 8 & 74  \\
\quad \quad Public Unsafe  & 6 & 27  \\
\midrule
Accepts user-provided code & 4 & 12  \\
\quad Has unsafe code  & 3 & 5  \\

\bottomrule
\end{tabular}
\caption{Characterization of unsafe code (methods) and user-provided code in the user-defined smart pointer types.}
\label{tab:unsafe_characterization}
\vspace{-0.1in}
\end{table}

\subsection{Implementation Properties }

Table~\ref{tab:unsafe_characterization} characterizes two implementation properties of the user-defined smart pointers that may affect their spatial invariants: (1) whether they use unsafe code (e.g, unsafe blocks and methods),  and (2) whether they accept user-provided code, such as a closure, motivated by prior vulnerabilities as seen in~\autoref{subsec:incorrect_metadata}. We find that 14 of the 18 user-defined types contain unsafe code, with an average of 17 unsafe blocks per type. Of the 211 methods containing unsafe code, $65\%$ are safe methods. This indicates that user-defined smart pointer implementations are responsible for preserving the spatial invariants in these safe methods that contain unsafe code, as required for soundness. However, $36\%$ of the unsafe methods are public indicating that some user-defined smart pointers rely on the callers to preserve the required invariants.

While the remaining four types (\texttt{TinyVec},
\texttt{SparseSet}, \texttt{Attributes}, and \texttt{IfdEntry}) do not themselves contain any unsafe code, we observe spatial invalidations among these types (as seen in Table~\ref{tab:confirmed_types}). 
Although these types contain their own spatial metadata, they rely on safe methods of the standard smart pointers to access memory.  Therefore, for these four types spatial invariant violations result in runtime failures, such as panics, or incorrect program behavior, rather than a memory error. In contrast, the other 14 types employ unsafe code to implement functionality or to improve performance beyond what can be achieved through safe interfaces of existing standard smart pointers.


We find that four of the confirmed user-defined types  \texttt{TinyVec, SmallVec, SliceDeque, Tendril}  have 12 methods that accept user-provided code, of which 5 methods (42\%) contain unsafe code.
Manual inspection shows that these methods are mostly
modeled after standard smart pointer methods that accept
user-provided code to determine which values are inserted
into or removed from the underlying memory object.  Accordingly, the user-provided code in these types is intended to operate on the values in the memory object rather than directly manipulate the pointer or its spatial metadata. User-provided code that directly manipulates the pointer or its spatial metadata can introduce vulnerabilities if handled incorrectly, as illustrated by the two vulnerabilities discussed in~\autoref{subsec:incorrect_metadata}.






\subsection{Spatial Invalidation and Propagation} 
Table~\ref{tab:confirmed_types} presents the total number of  pointer updates, propagations, and raw pointer operations found for the user-defined types.
We find that 17 types (94\%) exhibit pointer updates and 9 types (50\%) exhibit pointer propagations, of which 6 types (33\%) exhibit propagation with spatial invalidation. This indicates that spatial invalidations are common across user-defined smart pointers, specifically pointer updates. Further, we find that 13 types (72\%) exhibit raw pointer operations that may rely on spatial metadata for memory safety. As pointer updates include reallocations and metadata updates, which are not classified as raw pointer operations (per~\autoref{sec:model}), four types exhibit pointer updates without raw pointer operations.

We  identify $611$ pointer updates and  $3,770$ raw pointer operations for user-defined smart pointers, with metadata updates accounting for 64\%  of pointer updates. 
We observe a similar trend for standard smart pointers, which exhibit $36,114$ pointer updates and $186,181$ raw pointer operations, with 72\% of pointer updates corresponding to metadata updates. This indicates that metadata updates dominate pointer updates across both standard and user-defined smart pointers.  The metadata updates reflect changes to the underlying object, such as reallocations or changes in memory used, and are necessary to preserve spatial invariants.


Of the $664$ user-defined smart pointer propagations, $338$ (51\%) involve spatial invalidation. In comparison, standard smart pointers exhibit $29,937$ propagations, of which only $4,366$ ($15\%$)  involve spatial invalidation.  
Although  six user-defined types exhibit propagation with spatial invalidation, \texttt{BytesMut} accounts for 74\% of these propagations.
Several vulnerabilities in Section~\ref{sec:vulnerabilities} arise during propagation. Our analysis identifies no evidence of recovery for $9$ pointer updates and $10$ propagation operations with spatial invalidation, which we discuss further in~\autoref{subsec:case_study}.

Standard smart pointers exhibit more total pointer updates, propagations, and raw pointer operations, but also have approximately five times as many instances as user-defined smart pointers. Furthermore, spatial invalidations occur across 17 user-defined smart pointer types, which may have varying safety invariants.

 We find that two (11\%) of the user-defined types exhibit escapes to FFI indicating that this is less common. However, prior vulnerabilities~\cite{openSSLCVE} have involved escapes to FFI accompanied by spatial invalidation.
Although there are only 12 escapes for user-defined smart pointers, 9 involve pointer arithmetic or type casts (i.e., potential invalidation) before the FFI call, which means escapes to FFI from user-defined smart pointers need to be checked to avoid vulnerabilities.





\begin{figure}[t]
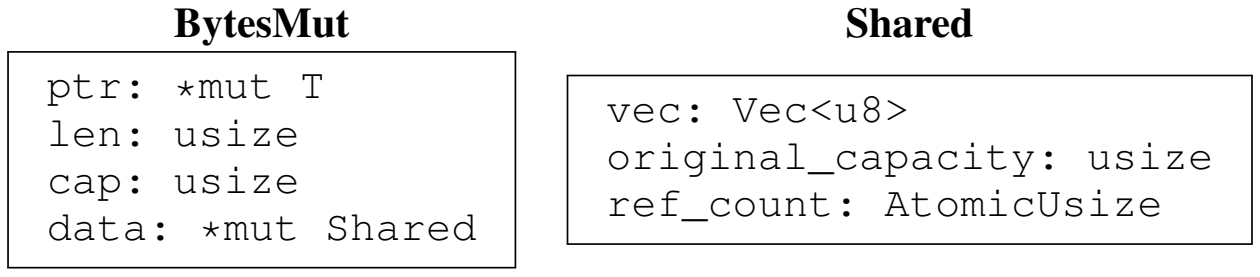

\centering
\resizebox{\linewidth}{!}{
\begin{tabular}{c c}
\textbf{BytesMut} & \textbf{Shared} \\
\fbox{\begin{tabular}{l}
\texttt{ptr: *mut T} \\
\texttt{len: usize} \\
\texttt{cap: usize} \\
\texttt{data: *mut Shared}
\end{tabular}}
&
\fbox{\begin{tabular}{l}
\texttt{vec: Vec<u8>} \\
\texttt{original\_capacity: usize} \\
\texttt{ref\_count: AtomicUsize}
\end{tabular}}
\end{tabular}%
}
\caption{The structure of \texttt{BytesMut} and its shared metadata object (\texttt{Shared}).}
\label{fig:case_study_bytes_mut}
\end{figure}

\subsection{Spatial Invariant Recovery and Preservation}
\label{subsec:case_study}

\paragraph{\textbf{Complex Recovery}}
Our analysis identified 10 propagation and 9 update  operations without identifiable metadata recovery, as defined in~\autoref{sec:methodology}, in the \texttt{BytesMut}  smart pointer type in the \texttt{mdbook} program. Manual inspection shows that these operations were flagged as lacking recovery because \texttt{BytesMut} maintains spatial metadata across multiple fields and representations, whereas our analysis assumes a single capacity representation.

\texttt{BytesMut} represents a mutable view (with an offset applied) into a memory object, and allows for multiple shared views (multiple pointers) over the same memory object.  Figure~\ref{fig:case_study_bytes_mut} presents the layout of the \texttt{BytesMut} type and the associated \texttt{Shared} type. The fields \texttt{len} and \texttt{cap} describe the spatial metadata of the view, i.e., with respect to the offset applied, while the pointer field \texttt{ptr} points to an offset within the memory object. The \texttt{data} pointer field points to either a metadata object of type~\texttt{Shared} which describes the size of the entire memory object, or directly encodes the spatial metadata (size) of the memory object in this pointer field's bits. Thus, \texttt{BytesMut} maintains spatial metadata across multiple fields and representations for the entire memory object and the view.

Our analysis conservatively assumes a single capacity representation, specifically it identifies the capacity of the entire memory object represented by the \texttt{data} field. However, the pointer updates and propagations recover the spatial metadata using the view-level  metadata in the  \texttt{cap} field. This causes these 19 operations to be flagged as lacking identifiable recovery.  This case study highlights the complexity of user-defined types where spatial metadata may span multiple fields and representations, making it challenging to identify spatial invariants.

\paragraph{\bf Evaluating Preservation}
\label{para:culpa}
We evaluated CULPA on eight known spatial vulnerabilities. Table~\ref{tab:culpa_vulns}
reports the detection outcomes for these vulnerabilities. CULPA detected one, missed five, and crashed on two. These results highlight limitations in detecting vulnerabilities that arise from failures to preserve spatial invariants.




\begin{table}[!ht]
\centering
\footnotesize
\begin{tabular}{ll}
\toprule
\textbf{Vulnerability} & \textbf{Result} \\
\midrule
CVE-2019-15554    & Runtime crash \\
CVE-2021-25900    & Runtime crash \\
CVE-2026-25541    & Not detected \\
RUSTSEC-2025-0053 & Not detected \\
RUSTSEC-2022-0079 & Not detected \\
CVE-2021-45694    & Detected  \\
RUSTSEC-2021-0015 & Not detected \\
CVE-2023-41051    & Not detected \\
\bottomrule
\end{tabular}
\caption{CULPA results for eight known vulnerabilities.
Runtime crash indicates that the analysis did not complete.}
\label{tab:culpa_vulns}
\end{table}

\section{Future Smart Pointer Management}
\label{sec:future}

In the future, we would like to ensure that all invalidations of smart pointer are  recovered correctly to restore spatial invariants and thus preserve spatial memory safety.  
Our study of existing defenses (\autoref{sec:defenses}) suggests that preventing spatial invariant violations requires  addressing three challenges.



\paragraph{\bf Identifying Spatial Invariants}
The first challenge is to identify the spatial invariants of user-defined smart pointers. In particular, we want to identify how user-defined types encode spatial metadata across multiple fields and how the relationships among those fields express spatial invariants, e.g., as seen in \texttt{BytesMut} in \autoref{subsec:case_study}. 
While Rust is working toward language-level support~\cite{rustUnsafeFieldsRFC,rustUnsafeFieldsGoal} that can help identify the fields involved in spatial invariants, determining how those fields express the necessary spatial invariants remains an open problem. 

An open question is whether the encoding of spatial invariants in  user-defined smart pointer types  can be automatically inferred or whether some classes of user-defined smart pointers require manual annotations.  The trade-off between automation and annotation burden is central to this challenge: automatic inference would be more scalable but may be infeasible for complex invariants, while manual annotations impose a significant burden on developers and may be error-prone.

\paragraph{\bf Validation}
The second challenge is to validate that the spatial invariants of smart pointers are recovered after invalidation and before subsequent uses that rely on those pointers.  Researchers have found that the spatial safety can be validated for many pointers despite unsafe operations (e.g., pointer arithmetic) that may invalidate their safety~\cite{huang2022taming,huang2024top}.  However, we have found that such techniques are not directly applicable to smart pointers in Rust.  First, these spatial memory safety validation techniques in C rely on determining concrete allocation sizes of objects and pointer offsets.  In Rust, we find that many smart pointers are applied specifically to variable-size data structures, such as vectors.  In general, soundness in Rust requires  reasoning about spatial safety for all admissible inputs to safe interfaces, which includes reasoning about relational invariants among the pointer and metadata fields such as length and capacity. For unsafe interfaces, validation may also require establishing that callers preserve the required spatial invariants, which may involve variable sizes and offsets. Therefore, validation must account for both the smart pointer type implementation and the contexts in which the smart pointer is used as required by the operation.



 Rust's distinction between safe and unsafe interfaces establishes explicit safety boundaries. Developers can use unsafe interfaces to denote operations that can invalidate spatial invariants, even when their implementations do not require unsafe code as identified by recent work~\cite{cheng2026illusion}.
However, while the unsafe designation establishes safety
obligations, it does not explicitly specify them. As demonstrated
by our study, these obligations can be complex and span multiple
operations. This raises the question of whether Rust's notion of
unsafe should be complemented by more expressive mechanisms for
specifying safety requirements. 

Rust's experimental {\em contracts} feature~\cite{rustContracts} provides a more expressive mechanism for specifying function-level requirements and guarantees through preconditions and post conditions respectively.
 However, developers must specify these conditions manually, and
 ensuring spatial memory safety may require reasoning about invariants at intermediate points within functions rather than only at function boundaries. In addition, reasoning about invariants may extend beyond function boundaries, as in the case of escapes.

\paragraph{\bf Preserving Functionality and Performance}
The third challenge is to preserve the functionality and performance that motivate the use of user-defined smart pointers while enabling scalable validation and, when needed, enforcement of their spatial invariants.


Automating validation may benefit from changes that restrict smart pointer representations and operations.
Restricting smart pointer representations to encode metadata in specific ways would limit flexibility developers rely on for performance optimizations. For example, smart pointer types such as \textsc{SmallVec} and \textsc{TinyVec} store small buffers  on the stack commonly and move them to a separate heap allocation as they grow, varying the metadata depending on the underlying storage. Similarly, restricting smart pointer creation and invalidation operations across language boundaries, through FFI, could simplify validation but limit interoperability with libraries in other languages. For example, user-defined smart pointer \textsc{SliceRingBuffer} relies on virtual memory mapping optimizations achieved through FFI to improve performance.

Finally, when spatial safety cannot be validated statically, runtime checks may be required.  Determining the most effective way to add runtime checks for Rust, even as a combination of checks as examined for C programs~\cite{george24usenix,wagner2015asap}, is future work.

\section{Conclusion}

Smart pointers  provide safe abstractions for memory
management, but incorrect management of spatial invariants
can introduce memory-safety vulnerabilities despite Rust's
guarantees.
We conducted the first systematic study of spatial invariant management in smart pointers. We  characterized how spatial invariants may be invalidated through a study of reported vulnerabilities and derived a model capturing how these invariants should be managed throughout the smart pointer lifecycle. 
We evaluated existing Rust memory-safety defenses and found gaps in their ability to protect these invariants.
Using our model, we studied the 95 most-downloaded Rust programs, identifying 18 user-defined smart pointer types and observing spatial invalidations in both user-defined and standard smart pointers.
Our findings highlight the need for defenses that reason about spatial invariants throughout the smart pointer lifecycle.


\bibliographystyle{IEEEtran}
\bibliography{refs}{}

\appendices

\section{ Vulnerability Advisories}
\label{app:vulnerabilities}

\begin{table}[!ht]
\centering
\footnotesize
\begin{tabular}{@{}lp{0.72\columnwidth}@{}}
\toprule
\textbf{Class} & \textbf{Advisory IDs} \\
\midrule

Spatial (17) &
RUSTSEC-2022-0079,
CVE-2023-41051,
RUSTSEC-2022-0074,
CVE-2021-26951,
CVE-2018-21000,
CVE-2021-45694,
RUSTSEC-2023-0032~\textsuperscript{*},
CVE-2026-41898~\textsuperscript{*},
RUSTSEC-2024-0442,
RUSTSEC-2025-0109,
CVE-2018-1000657,
CVE-2019-15554,
CVE-2021-25900,
CVE-2026-25541,
RUSTSEC-2025-0053,
CVE-2021-45707~\textsuperscript{*},
RUSTSEC-2025-0166
\\

\bottomrule
\end{tabular}
\caption{Advisories for the collected smart pointer
vulnerabilities. $^{*}$ indicates vulnerabilities that involve escapes.}
\label{tab:vulnerability_advisories}
\end{table}

Table~\ref{tab:vulnerability_advisories} lists the
advisories for the vulnerabilities analyzed in
Section~\ref{sec:vulnerabilities}.
We identify spatial vulnerabilities involving smart pointers from the RustSec~\cite{rustSecDB} database that arise from changes to the pointer values, spatial metadata, or allocated memory regions. We search RustSec using keywords such as buffer overflow then manually select cases illustrating the different vulnerability mechanisms rather than attempting an exhaustive enumeration. We analyze 17 spatial memory errors. 


\end{document}